\documentclass[twocolumn]{aastex63}

\usepackage{amsmath}
\usepackage{amssymb}
\usepackage{graphicx}
\usepackage{hyperref}

\newcommand{\tess}{\emph{TESS}}

\shorttitle{LSF Widths in iSHELL Spectra}
\shortauthors{El Mufti}

\begin{document}

\title{Order-Dependent LSF Widths and Detector-Interval Sensitivity in iSHELL Near-Infrared Spectra}

\correspondingauthor{Mohammed El Mufti}
\email{mabdall@gmu.edu}

\author[0000-0001-8364-2903]{Mohammed El Mufti}
\affiliation{Department of Physics and Astronomy, George Mason University, 4400 University Drive, Fairfax, VA 22030, USA}
\affiliation{University of Khartoum, Faculty of Science, Department of Physics, P.O. Box 321, Khartoum 11111, Sudan}

\begin{abstract}
The instrumental line spread function (LSF) is a central component of forward modeling for precision radial-velocity (RV) measurements. In this work, we examine the behavior of fitted LSF-width parameters in high-resolution near-infrared spectra obtained with the iSHELL spectrograph. We use 418 K-band spectra of the planetary host TOI~461, collected over 39 observing nights, and analyze them with the \texttt{pychell} forward-modeling framework. Our investigation focuses on the fitted LSF-width parameter, $a_0$, and its dependence on spectral order and selected detector interval. The fitted $a_0$ values differ among the examined spectral orders, with values of approximately 0.011
in order 228 and values reaching the upper boundary of the allowed fitting interval ($a_0=0.014$) in order 216, while orders 225 and 223 show intermediate distributions. The fitted values also depend on the detector interval used within order 222. These results provide an empirical characterization of order-dependent LSF widths and detector-interval dependence of the fitted LSF-width parameter. The analysis does not implement a new spatially varying LSF prescription, nor does it establish that the observed RV scatter is an instrumental-precision measurement. TOI~461 is a known planetary system with intrinsic RV variability, and we therefore distinguish the behavior of the fitted LSF parameter from the total scatter in the extracted RVs. We place these results in the context of previous iSHELL LSF work and discuss the limitations of the present data set and modeling experiments.
\end{abstract}


%%%%%%%%%%%%%%%%%%%%%%%%%%%%%%%%%%%%%%%%%%%%%%%%%%%%%%%%%%%%
\section{Introduction}
\label{sect:intro}
%%%%%%%%%%%%%%%%%%%%%%%%%%%%%%%%%%%%%%%%%%%%%%%%%%%%%%%%%%%%

High-resolution radial-velocity (RV) spectroscopy is an important method for measuring the masses and orbital properties of exoplanets. In the near-infrared (NIR), precision RV observations are particularly useful for cool stars, which emit a substantial fraction of their flux at these wavelengths. However, NIR RV measurements are affected by telluric absorption, instrumental-profile variations, and degeneracies among the components of spectral forward models \citep{Bean2010,Fischer2016}.

Forward modeling addresses these challenges by constructing a synthetic representation of the observed spectrum. The model combines a stellar spectrum with telluric absorption, instrumental throughput, wavelength calibration, and convolution by the instrumental line spread function (LSF). The RV is obtained by optimizing the Doppler shift and other model parameters to match the observed spectrum \citep{Valenti1995,Butler1996}. Consequently, the inferred RVs can depend on how accurately the LSF is represented.

The importance of instrumental-profile modeling is well established. Iodine-cell forward-modeling techniques, for example, incorporate the LSF directly into the spectral model and account for its behavior over the detector \citep{Valenti1995,Butler1996}. Instrumental stability, calibration, and data-reduction systematics are also central to modern high-resolution spectrographs and precision RV programs \citep{Pepe2010,Fischer2016,Dumusque2021}. These considerations are not unique to optical instruments and are relevant to NIR spectrographs, where telluric absorption and dense stellar and gas-cell features can complicate the determination of the instrumental profile.

The iSHELL spectrograph on the NASA Infrared Telescope Facility (IRTF) has been used for precision NIR RV measurements \citep{Rayner2016,Cale2019}. The \texttt{pychell} framework developed for iSHELL performs forward modeling of stellar, telluric, gas-cell, and instrumental components \citep{Cale2019}. Importantly, Cale et al. (2019) already examined the effects of LSF parameterization, including the possibility of allowing the LSF to vary within an order. They showed that increasing LSF flexibility does not automatically improve RV precision and can introduce additional degeneracies. Thus, the existence of LSF variability, and the need to model it carefully, are not new claims of the present work.

Instead, this paper presents an empirical examination of the fitted LSF-width parameter in a set of iSHELL observations of TOI~461. We focus on the behavior of the parameter $a_0$ across selected spectral orders and across selected detector intervals within order 222, using the existing forward-modeling experiments performed on the iSHELL observations. The goal is to document the behavior found in these fits and to clarify what can and cannot be inferred from them. We do not introduce a new chromatic LSF algorithm, and we do not claim that the present experiments solve the LSF-modeling problem.

TOI~461 is a planetary system with two transiting sub-Neptune planets  \citep{Tuson2023}. Their HARPS observations show radial-velocity variability at approximately the $\pm15~\mathrm{m\,s^{-1}}$ level. Accordingly, the RV scatter in our iSHELL time series cannot be interpreted as a direct measure of instrumental precision without accounting for the astrophysical signal. We therefore use the RV measurements primarily as diagnostics of the forward-modeling procedure and focus on the fitted LSF-width parameter as the subject of this study. 

The paper is organized as follows. Section~\ref{sect:observations} describes the observations. Section~\ref{sect:methods} summarizes the forward-modeling framework and the existing experiments relevant to the LSF analysis. Section~\ref{sect:results} presents the order-dependent behavior of the fitted LSF parameter and its sensitivity to the selected detector interval. Section~\ref{sect:discussion} discusses the results in the context of previous work and identifies the limitations of the present analysis. Section~\ref{sect:conclusions} summarizes our conclusions.

%%%%%%%%%%%%%%%%%%%%%%%%%%%%%%%%%%%%%%%%%%%%%%%%%%%%%%%%%%%%
\section{Observations} 
\label{sect:observations}
%%%%%%%%%%%%%%%%%%%%%%%%%%%%%%%%%%%%%%%%%%%%%%%%%%%%%%%%%%%%

We analyze high-resolution NIR spectra of TOI~461 (TIC~4646810; HD~15906) obtained with the iSHELL spectrograph on the NASA IRTF \citep{Rayner2016}. TOI~461 was observed by the Transiting Exoplanet Survey Satellite (\tess) in Sectors 4 and 31. The system was subsequently characterized by \citet{Tuson2023}, who reported two transiting
sub-Neptune planets.

The iSHELL observations were obtained in KGAS mode, which uses a $^{13}$CH$_4$ absorption gas cell for wavelength calibration and instrumental monitoring. Between UT 2019 June 6 and UT 2021 December 12, we collected 418 spectra over 39 observing nights, with approximately 6--18 epochs per night. Each exposure had an integration time of 300 s. The signal-to-noise ratio (S/N) per spectral pixel ranged from 86 to 255 near the blaze peak. The analysis presented here uses the extracted one-dimensional K-band spectra and the spectral orders examined in the original forward-modeling study.

Because TOI~461 hosts planets and exhibits intrinsic Doppler variability, its observed RV time series includes astrophysical variability in addition to any instrumental and modeling contributions. We do not fit or subtract a new Keplerian model in this work. Consequently, we do not interpret the total RV scatter as an independent estimate of the instrumental RV precision.

%%%%%%%%%%%%%%%%%%%%%%%%%%%%%%%%%%%%%%%%%%%%%%%%%%%%%%%%%%%%
\section{Forward-Modeling Framework and LSF Experiments}
\label{sect:methods}
%%%%%%%%%%%%%%%%%%%%%%%%%%%%%%%%%%%%%%%%%%%%%%%%%%%%%%%%%%%%

\subsection{The \texttt{pychell} forward model}

We analyze the extracted spectra with the \texttt{pychell} forward-modeling framework \citep{Cale2019}. In this approach, the observed spectrum is represented by a model that includes the stellar spectrum, telluric absorption, the gas-cell spectrum, a continuum or throughput function, a wavelength solution, and convolution with an instrumental LSF. The RV is obtained by optimizing the Doppler shift of the stellar component while fitting the other model components.

The observed spectrum can be represented schematically as
\begin{equation}
F_{\mathrm{obs}}(\lambda) =
C(\lambda)
\left[
F_{\star}(\lambda; v_{\mathrm{RV}})
T_{\mathrm{tell}}(\lambda)
T_{\mathrm{gas}}(\lambda)
\otimes \mathrm{LSF}(\lambda)
\right]
+ \epsilon(\lambda),
\label{eq:forward_model}
\end{equation}
where $C(\lambda)$ represents the continuum or instrumental throughput function, $F_{\star}$ is the Doppler-shifted stellar spectrum, $T_{\mathrm{tell}}$ and $T_{\mathrm{gas}}$ represent the telluric and gas-cell transmission spectra, respectively, $\mathrm{LSF}$ is the instrumental line spread function, and $\epsilon$ represents the residual noise. The wavelength solution defines the wavelength coordinate used to evaluate the model components.

The LSF describes the instrumental broadening applied to the intrinsic spectrum. In the experiments discussed here, the LSF was represented by a simplified Gaussian form and its fitted width was characterized by the parameter $a_0$. We retain the notation $a_0$ used in the original analysis. The numerical values quoted below are values of this fitted model parameter; they should not be interpreted as a direct, model-independent measurement of the physical spectrograph resolution.

\subsection{Experiments used for the LSF comparison}

The forward-modeling investigation explored multiple model components and optimization choices. Most of those experiments were intended to diagnose RV systematics and are not the focus of this paper. We restrict the present discussion to the LSF experiments that provide the relevant comparisons. 

The experiment numbers used throughout this paper refer to the original identifiers assigned during the broader forward-modeling investigation. That investigation comprised 26 primary experiments, together with two additional configurations labeled 10.1 and 11.1, for a total of 28 configurations. We retain the original identifiers to preserve traceability to the original analysis and its corresponding model configurations.

Experiment~\#25 extended the fit to the spectral orders analyzed in the original study, using a Gaussian LSF with a floating $a_0$ parameter. The model configuration included a fixed telluric velocity of $-70~\mathrm{m\,s^{-1}}$, a four-parameter continuum, a quadratic wavelength solution, eight spectral-sampling points, the updated stellar-template procedure, no saturated-flux clipping, 400-pixel detector-edge trimming, and continuum bounds of 0.8--1.2. The LSF parameter was allowed to vary over the interval $0.009 \leq a_0 \leq 0.014$. Representative fits for orders 228, 216, 225, and 223 are used to illustrate the order-dependent behavior of the fitted LSF-width parameter. For experiment~\#25, the LSF fitting was performed using iteration 10, with the same forward-modeling configuration applied across the selected spectral orders. This allows the fitted LSF-width parameter, $a_0$, to be compared across orders under a common set of modeling conditions.

Experiment~\#26 examined the behavior of $a_0$ within order 222 using three detector intervals: pixels 824--1224, 624--1424, and 424--1624. The remaining forward-modeling settings followed those adopted for the LSF investigation, including 400-pixel detector-edge trimming. The three intervals differ in their detector coverage and were used to compare the fitted parameter under different amounts of included spectral information. These intervals are nested and differ in their detector coverage. They therefore provide a comparison of the fitted parameter across different detector intervals within the same spectral order; they do not constitute a continuous reconstruction of the LSF at every detector pixel.  

The experiments were not designed as a complete calibration survey of every order and every detector position. In particular, the figures show selected representative orders and detector intervals. We therefore limit our conclusions to the behavior visible in these existing fits.

The forward-modeling investigation comprised a broader set of experiments exploring model parameterization, template construction, spectral-order selection, and detector treatment. The present study focuses on the subset most directly relevant to the fitted LSF-width parameter: the detector-edge trimming comparison, the order-dependent LSF comparison, and the detector-interval comparison. A summary of these experiments and their original identifiers is provided in Appendix A. Other optimization experiments are not discussed further because they do not directly address the scope of the present study.

%%%%%%%%%%%%%%%%%%%%%%%%%%%%%%%%%%%%%%%%%%%%%%%%%%%%%%%%%%%%
\section{Results}
\label{sect:results}
%%%%%%%%%%%%%%%%%%%%%%%%%%%%%%%%%%%%%%%%%%%%%%%%%%%%%%%%%%%%

\subsection{Order-dependent behavior of the fitted LSF parameter}
\label{sec:order-results}

The results of experiment~\#25 show that the fitted LSF-width parameter differs among the examined spectral orders. The fitted values are concentrated around approximately
0.011 in order~228 and around 0.014 in order~216, while orders~225 and~223 exhibit intermediate distributions. Importantly, values reaching the upper boundary of the allowed fitting interval ($a_0=0.014$) are present in all four displayed orders,
although the degree of accumulation varies among them. This accumulation is particularly pronounced in order~216. Consequently, values at the upper boundary may reflect parameter-boundary limitations rather than unconstrained measurements of the LSF width. The apparent order dependence of $a_0$ should therefore be interpreted
with the fitting constraints in mind.

The trend is not perfectly uniform. The original analysis noted a departure from the broader order-to-order trend near order 220 and suggested that the stronger telluric and gas-cell absorption features in that order may contribute to the behavior. We retain this as a possible explanation rather than a demonstrated cause. The present analysis does not isolate the effects of individual spectral features or quantify their contribution to the fitted LSF parameter.

\begin{figure*}[t]
\centering
\includegraphics[width=0.48\textwidth]{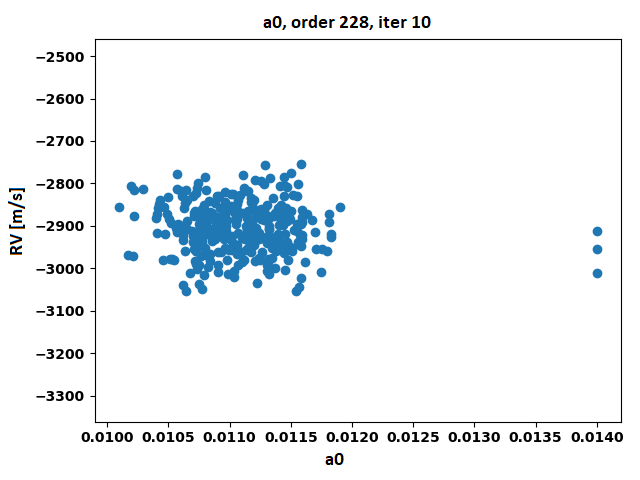}
\includegraphics[width=0.48\textwidth]{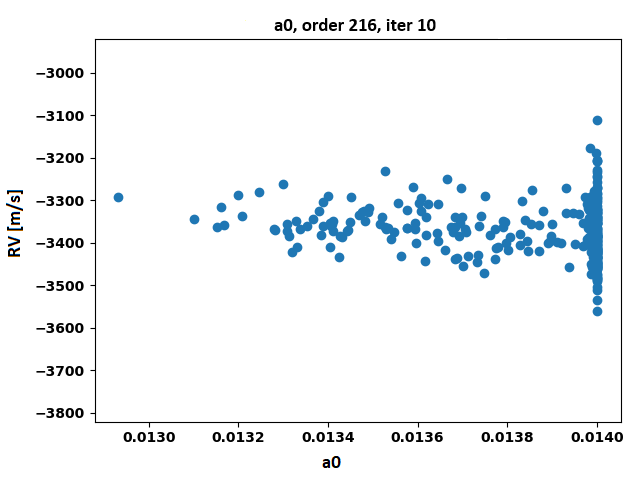}
\includegraphics[width=0.48\textwidth]{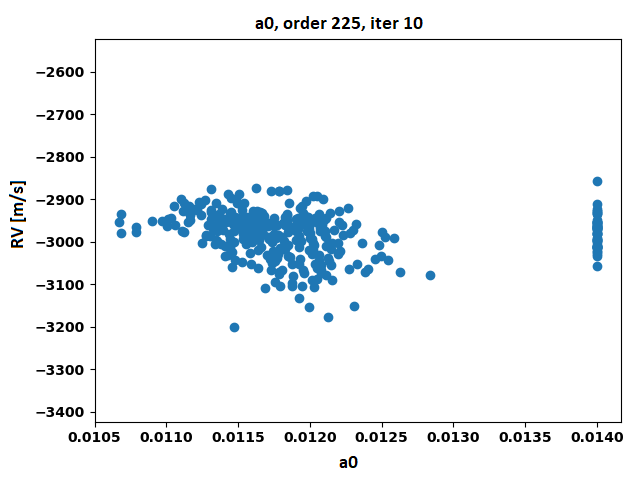}
\includegraphics[width=0.48\textwidth]{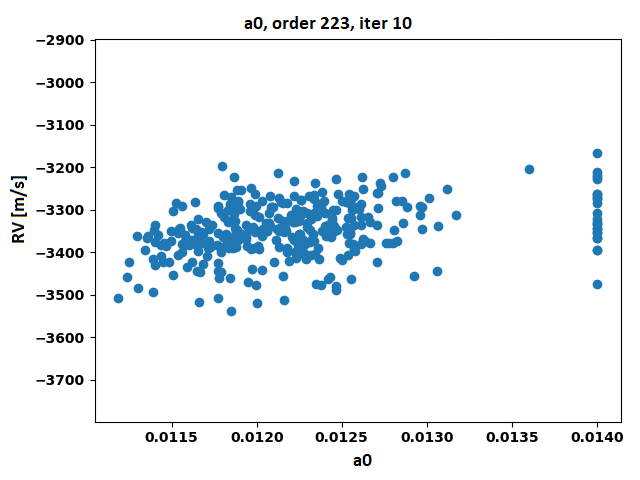}
\caption{Representative order-level distributions of the fitted LSF-width parameter $a_0$ from experiment~\#25. The displayed results illustrate differences in the preferred $a_0$ values among selected iSHELL spectral orders. The fits were obtained using the common forward-model configuration described in Section~\ref{sect:methods}. These panels are representative examples and do not constitute a complete numerical characterization of every spectral order.}
\label{fig:orders}
\end{figure*}

Figure~\ref{fig:orders} presents representative order-level results from the existing fits. These panels illustrate the range of fitted $a_0$ values in selected orders. They should be read as representative examples from experiment~\#25, rather than as a complete numerical map of $a_0$ over every order and detector coordinate.

\subsection{Detector-Interval Dependence}
\label{sec:intraorder-results}

Experiment~\#26 examined the fitted LSF parameter in order 222 using three detector intervals: 824--1224, 624--1424, and 424--1624 pixels. The resulting distributions differ, indicating that the fitted value of $a_0$ depends on the detector interval included in the forward model. The three detector intervals have different widths and therefore contain different amounts of spectral information. Consequently, differences in the fitted LSF-width parameter may arise from changes in the spectral information available to constrain the forward model, and potentially from spatial variations in the
instrumental profile. The present experiment does not independently separate these effects. Thus, this experiment demonstrates the sensitivity of the fitted LSF parameter to the selected detector interval, rather than independently establishing a continuous spatial variation of the physical instrumental LSF. 

\begin{figure*}[t]
\centering
\includegraphics[width=0.32\textwidth]{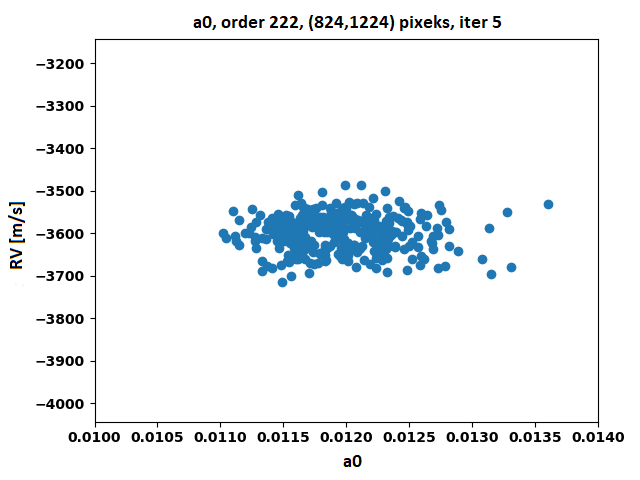}
\includegraphics[width=0.32\textwidth]{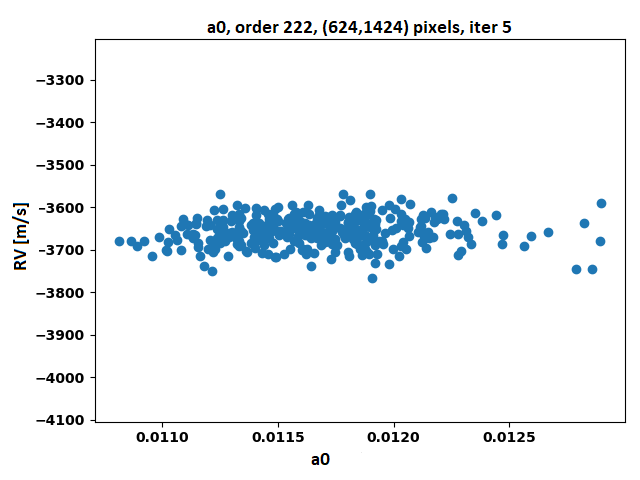}
\includegraphics[width=0.32\textwidth]{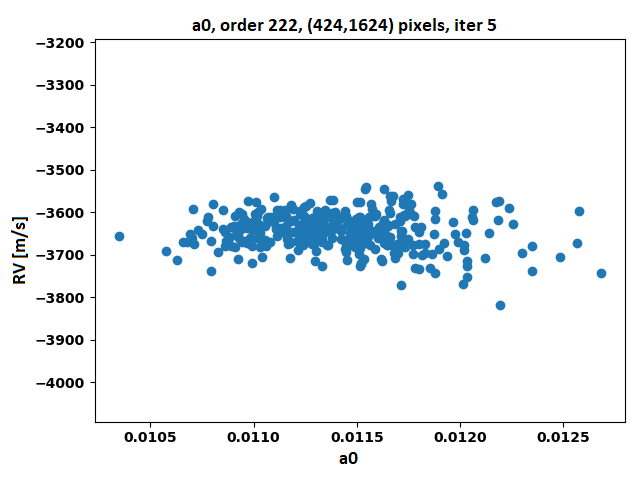}
\caption{Fitted LSF-width parameter $a_0$ for order 222 using the three detector intervals examined in experiment~\#26: 824--1224, 624--1424, and 424--1624 pixels. The different distributions show that the inferred parameter depends on the detector interval included in the fit. Since the intervals have different spectral coverage, this comparison does not by itself distinguish instrumental variation from changes in parameter constraints associated with the included spectral information.}
\label{fig:chunks}
\end{figure*}

Figure~\ref{fig:chunks} shows the three existing detector-interval results for order 222. We therefore describe this result as detector-interval dependence rather than as a direct measurement of continuous spatial variations in the instrumental LSF.

\subsection{Sensitivity to detector trimming} 

\begin{figure*}[t]
\centering
\includegraphics[width=0.48\textwidth]{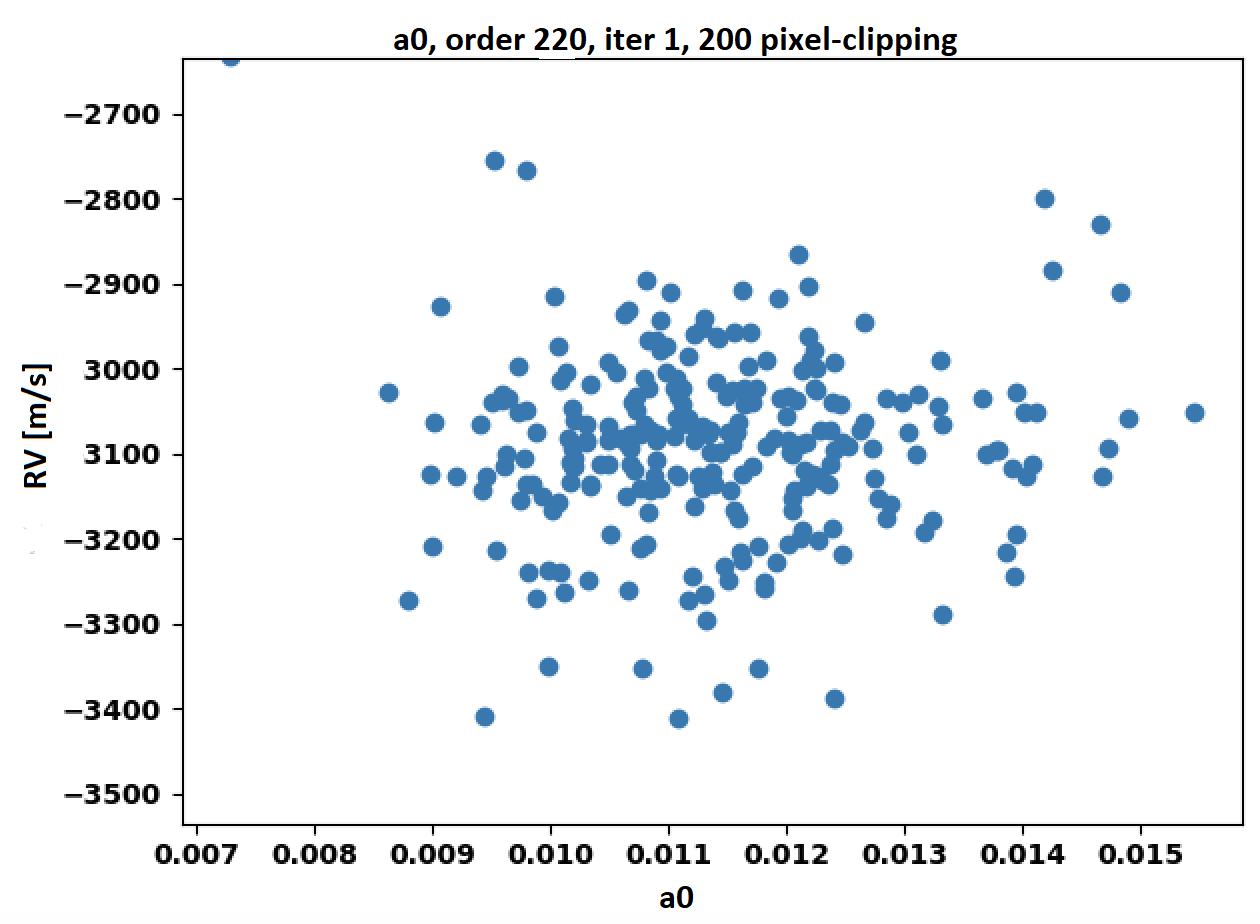}
\includegraphics[width=0.48\textwidth]{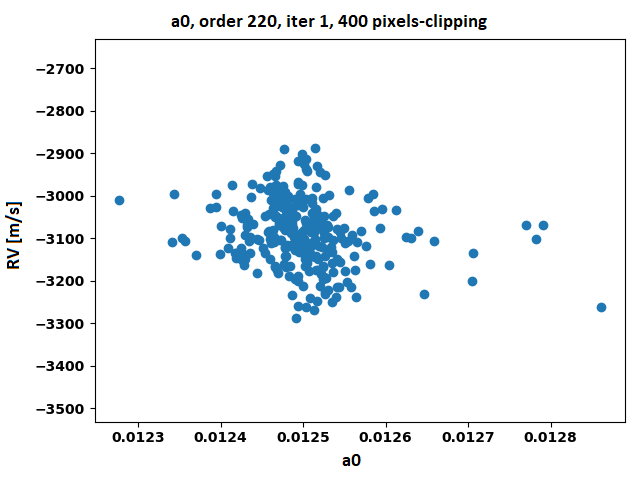}
\caption{Comparison of the fitted LSF-width parameter \(a_0\) for order 220 using 200-pixel and 400-pixel detector-edge trimming. The narrower distribution obtained with greater trimming illustrates the sensitivity of the fitted LSF parameter to the detector interval included in the forward-modeling fit.}
\label{fig:trimming}
\end{figure*}

We also examined the sensitivity of the fitted LSF-width parameter to detector-edge trimming (original experiment~\#15). Figure~\ref{fig:trimming} compares the fitted $a_0$ distributions for 200-pixel and 400-pixel trimming in order~220. With 200-pixel trimming, the distribution spans approximately 0.0085--0.015, whereas with 400-pixel trimming it becomes substantially narrower, spanning approximately 0.0123--0.0128. This comparison indicates that the fitted LSF-width parameter is sensitive to the detector-edge treatment adopted in the forward modeling. The experiment also showed changes in the fitted water-vapor optical-depth parameter, although this behavior is not investigated further here. 

This comparison demonstrates that the fitted LSF parameter is sensitive to the detector region included in the fit. It also cautions against interpreting a narrower parameter distribution as proof of a more accurate physical LSF: excluding detector pixels changes the information available to constrain the model. We therefore treat detector trimming as a sensitivity test and not as a new general prescription for iSHELL RV extraction.

%%%%%%%%%%%%%%%%%%%%%%%%%%%%%%%%%%%%%%%%%%%%%%%%%%%%%%%%%%%%
\section{Discussion}
\label{sect:discussion}
%%%%%%%%%%%%%%%%%%%%%%%%%%%%%%%%%%%%%%%%%%%%%%%%%%%%%%%%%%%%

\subsection{Relation to previous iSHELL LSF work}

The dependence of precision RV measurements on the instrumental profile has been recognized for decades \citep{Valenti1995,Butler1996}. It is therefore not surprising that the fitted LSF parameter in iSHELL forward models may depend on wavelength and selected detector interval. More specifically, Cale et al. (2019) discussed LSF flexibility within iSHELL spectral orders and tested approaches that allowed the LSF to vary across an order. They also noted that increased flexibility can introduce degeneracies and does not necessarily reduce the RV scatter.

The present work does not claim the first detection of LSF variability in iSHELL, nor does it propose a new LSF parameterization. Its narrower contribution is to document the behavior of the fitted $a_0$ parameter in the existing TOI~461 forward-modeling experiments, including selected comparisons among spectral orders and detector intervals within order 222. These results provide an additional empirical example of how the fitted LSF parameter responds to order selection and detector coverage in this data set.

\subsection{Interpreting the fitted LSF parameter}

The fitted value of $a_0$ is determined jointly with other components of the forward model. The stellar template, telluric absorption, gas-cell features, continuum, wavelength solution, and LSF can have partially overlapping effects on the modeled spectrum. As a result, differences in $a_0$ should not automatically be attributed solely to changes in the physical instrumental profile.

This issue is particularly relevant for the order- and detector-interval comparisons. The order-level results were obtained using a common broad modeling configuration, which makes them more directly comparable than results assembled from different optimization experiments. Nevertheless, spectral orders differ in their line content and in the relative distribution of stellar, telluric, and gas-cell features. Similarly, the detector intervals in order 222 have different widths and spectral information content. These differences can affect the constraints on $a_0$.

An additional consideration is that the order-level fits are subject to the adopted parameter bounds. In experiment~\#25, fitted values reach the upper limit of $a_0=0.014$ in all four displayed orders, particularly in order~216. Thus, the observed distributions do not necessarily represent unconstrained estimates of the preferred LSF width. This limitation reinforces the need to interpret the apparent order dependence in terms of the fitted model parameter rather than as a direct measurement of physical changes in the instrumental profile.

The results therefore support the conclusion that the fitted LSF parameter is not represented by one invariant value across all of the examined fits. They do not, by themselves, uniquely identify the physical origin of every change in the fitted parameter.

\subsection{Astrophysical RV variability of TOI~461}

TOI~461 is not an RV standard star. Tuson et al. (2023) reported planetary RV variability at approximately the $\pm15~\mathrm{m\,s^{-1}}$ level in HARPS observations and discussed the system's planetary companions. The iSHELL RV time series analyzed here can therefore contain astrophysical Doppler variability in addition to instrumental effects and forward-modeling residuals.

For this reason, the total RV scatter, the evolution of the RV time series, and changes in goodness-of-fit statistics cannot be interpreted as direct measures of instrumental precision. We have not fitted or removed the known planetary signals in this study. Our conclusions about LSF behavior are consequently based on the fitted LSF parameter distributions and their dependence on order and detector interval, not on attributing the full RV scatter to instrumental systematics.

\subsection{Limitations}

Several limitations define the scope of the present results. First, the analysis uses one planetary host rather than an RV standard star. Second, the figures show selected orders and detector intervals rather than a complete numerical map of the fitted LSF parameter over all detector positions. Third, the detector intervals used for order 222 have different widths, so changes in the fitted parameter may reflect both spatial dependence and differences in the information content of each fit. Fourth, no new spatially varying LSF function is implemented or validated here.

A complete characterization would require a consistently sampled set of LSF measurements across all relevant orders and detector positions, together with a model that accounts for parameter covariances and astrophysical RV variability. Those steps are beyond the scope of the present paper and are not claimed as results of this work.

%%%%%%%%%%%%%%%%%%%%%%%%%%%%%%%%%%%%%%%%%%%%%%%%%%%%%%%%%%%%
\section{Conclusions}
\label{sect:conclusions}
%%%%%%%%%%%%%%%%%%%%%%%%%%%%%%%%%%%%%%%%%%%%%%%%%%%%%%%%%%%%

We examined the fitted LSF-width parameter in forward-modeled iSHELL spectra of TOI~461 using the existing \texttt{pychell} analysis. The results show that the fitted value of $a_0$ differs among the examined spectral orders and depends on the detector interval
used within order~222. In the order-level experiments, the fitted values are concentrated near 0.011 in order~228, while values reaching the upper fitting boundary
($a_0=0.014$) are present in all four displayed orders, with the strongest accumulation in order~216. These results demonstrate that the fitted LSF-width parameter is sensitive to the spectral order and detector interval under the adopted forward-modeling configuration. 

The detector-interval experiments demonstrate that the fitted LSF-width parameter depends on the selected detector interval. However, these results alone do not distinguish physical spatial variations in the instrumental LSF from differences in the spectral information available to constrain the forward model. Therefore, we interpret this result as evidence of detector-interval sensitivity rather than as a direct measurement of continuous spatial variations in the instrumental LSF. 

The interpretation of the RV time series is also limited by the astrophysical variability of TOI~461. Since the known planetary signals have not been modeled or removed here, the observed RV scatter cannot be used as a direct measure of instrumental performance. We therefore base our conclusions on the behavior of the fitted LSF parameter rather than on the total RV scatter.

Future work may extend this empirical examination with a consistently sampled LSF characterization across orders and detector positions and with explicit treatment of the astrophysical RV signal. Such work would be needed to test and validate a spatially dependent LSF prescription. The results presented here motivate that effort but do not constitute the implementation or validation of such a model.

%%%%%%%%%%%%%%%%%%%%%%%%%%%%%%%%%%%%%%%%%%%%%%%%%%%%%%%%%%%%
\section*{Data Availability}
%%%%%%%%%%%%%%%%%%%%%%%%%%%%%%%%%%%%%%%%%%%%%%%%%%%%%%%%%%%%

The data underlying this article will be shared on reasonable request to the corresponding author.

\section*{Code Availability}

This work used the \texttt{pychell} forward-modeling framework (Cale et al. 2019). The Julia scripts used for the forward modeling and post-processing of the iSHELL observations are publicly available at
\url{https://github.com/vandal-pat/Evidence-for-variables-LSF-}.

%%%%%%%%%%%%%%%%%%%%%%%%%%%%%%%%%%%%%%%%%%%%%%%%%%%%%%%%%%%%
\begin{acknowledgments}
%%%%%%%%%%%%%%%%%%%%%%%%%%%%%%%%%%%%%%%%%%%%%%%%%%%%%%%%%%%%

This work is based on observations obtained with the NASA Infrared Telescope Facility (IRTF), which is operated by the University of Hawai`i under contract with NASA. The author thanks the IRTF staff for their support during the observations. This paper includes data collected by the Transiting Exoplanet Survey Satellite (\tess), a NASA Astrophysics Explorer mission. Funding for the \tess\ mission is provided by NASA's Science Mission Directorate. This work made use of computational resources provided by the George Mason University High Performance Computing Center, including the Hopper and Argo clusters. The author acknowledges the developers of the \texttt{pychell} data-reduction and forward-modeling pipeline. The author is grateful to Peter Plavchan for supervision and guidance and to Bryson Cale for valuable discussions and assistance.

\end{acknowledgments}

\facilities{IRTF, TESS}

\software{\texttt{pychell} \citep{Cale2019}, NumPy \citep{Harris2020},
SciPy \citep{Virtanen2020}, Matplotlib \citep{Hunter2007},
Astropy \citep{Robitaille2013}}

\bibliography{ref}

@ARTICLE{Cale2019,
       author = {{Cale}, Bryson and {Plavchan}, Peter and {LeBrun}, Danny and {Gagn{\'e}}, Jonathan and {Gao}, Peter and {Tanner}, Angelle and {Beichman}, Charles and {Xuesong Wang}, Sharon and {Gaidos}, Eric and {Teske}, Johanna and {Ciardi}, David and {Vasisht}, Gautam and {Kane}, Stephen R. and {von Braun}, Kaspar},
        title = "{Precise Radial Velocities of Cool Low-mass Stars with iSHELL}",
      journal = {\aj},
         year = 2019,
        month = nov,
       volume = {158},
       number = {5},
          eid = {170},
        pages = {170},
          doi = {10.3847/1538-3881/ab3b0f},
archivePrefix = {arXiv},
       eprint = {1908.07560},
 primaryClass = {astro-ph.IM},
       adsurl = {https://ui.adsabs.harvard.edu/abs/2019AJ....158..170C}
}

@inproceedings{Rayner2016,
  author    = {Rayner, J. T. and Tokunaga, A. T. and Jaffe, D. T. and others},
  title     = {{iSHELL}: a 1--5 micron cross-dispersed echelle spectrograph for the {NASA} {Infrared Telescope Facility}},
  booktitle = {Ground-based and Airborne Instrumentation for Astronomy VI},
  series    = {Proc. SPIE},
  volume    = {9908},
  pages     = {990884},
  year      = {2016}
}

@ARTICLE{Fischer2016,
       author = {{Fischer}, Debra A. and {Anglada-Escude}, Guillem and {Arriagada}, Pamela and {Baluev}, Roman V. and {Bean}, Jacob L. and {Bouchy}, Francois and {Buchhave}, Lars A. and {Carroll}, Thorsten and {Chakraborty}, Abhijit and {Crepp}, Justin R. and {Dawson}, Rebekah I. and {Diddams}, Scott A. and {Dumusque}, Xavier and {Eastman}, Jason D. and {Endl}, Michael and {Figueira}, Pedro and {Ford}, Eric B. and {Foreman-Mackey}, Daniel and {Fournier}, Paul and {F{\H{u}}r{\'e}sz}, Gabor and {Gaudi}, B. Scott and {Gregory}, Philip C. and {Grundahl}, Frank and {Hatzes}, Artie P. and {H{\'e}brard}, Guillaume and {Herrero}, Enrique and {Hogg}, David W. and {Howard}, Andrew W. and {Johnson}, John A. and {Jorden}, Paul and {Jurgenson}, Colby A. and {Latham}, David W. and {Laughlin}, Greg and {Loredo}, Thomas J. and {Lovis}, Christophe and {Mahadevan}, Suvrath and {McCracken}, Tyler M. and {Pepe}, Francesco and {Perez}, Mario and {Phillips}, David F. and {Plavchan}, Peter P. and {Prato}, Lisa and {Quirrenbach}, Andreas and {Reiners}, Ansgar and {Robertson}, Paul and {Santos}, Nuno C. and {Sawyer}, David and {Segransan}, Damien and {Sozzetti}, Alessandro and {Steinmetz}, Tilo and {Szentgyorgyi}, Andrew and {Udry}, St{\'e}phane and {Valenti}, Jeff A. and {Wang}, Sharon X. and {Wittenmyer}, Robert A. and {Wright}, Jason T.},
        title = "{State of the Field: Extreme Precision Radial Velocities}",
      journal = {\pasp},
         year = 2016,
        month = jun,
       volume = {128},
       number = {964},
        pages = {066001},
          doi = {10.1088/1538-3873/128/964/066001},
archivePrefix = {arXiv},
       eprint = {1602.07939},
 primaryClass = {astro-ph.IM},
       adsurl = {https://ui.adsabs.harvard.edu/abs/2016PASP..128f6001F}
}

@article{Bean2010,
  author  = {Bean, Jacob L. and Seifahrt, Andreas and Hartman, Henrik and Nilsson, Hampus and Wiedemann, G{\"u}nter and Reiners, Ansgar and Dreizler, Stefan and Henry, Todd J.},
  title   = {The CRIRES Search for Planets Around the Lowest-Mass Stars. I. High-Precision Near-Infrared Radial Velocities with an Ammonia Gas Cell},
  journal = {The Astrophysical Journal},
  volume  = {713},
  number  = {1},
  pages   = {410--422},
  year    = {2010},
  doi     = {10.1088/0004-637X/713/1/410}
}

@ARTICLE{Butler1996,
       author = {{Butler}, R.~P. and {Marcy}, G.~W. and {Williams}, E. and {McCarthy}, C. and {Dosanjh}, P. and {Vogt}, S.~S.},
        title = "{Attaining Doppler Precision of 3 M s-1}",
      journal = {\pasp},
         year = 1996,
        month = jun,
       volume = {108},
        pages = {500},
          doi = {10.1086/133755},
       adsurl = {https://ui.adsabs.harvard.edu/abs/1996PASP..108..500B}
}

@ARTICLE{Valenti1995,
       author = {{Valenti}, Jeff A. and {Butler}, R. Paul and {Marcy}, Geoffrey W.},
        title = "{Determining Spectrometer Instrumental Profiles Using FTS Reference Spectra}",
      journal = {\pasp},
         year = 1995,
        month = oct,
       volume = {107},
        pages = {966},
          doi = {10.1086/133645},
       adsurl = {https://ui.adsabs.harvard.edu/abs/1995PASP..107..966V}
}

@article{Dumusque2021,
  author = {Dumusque, X. and others},
  title = {Radial Velocity Fitting Challenge and Systematics},
  journal = {Astronomy \& Astrophysics},
  volume = {648},
  pages = {A103},
  year = {2021},
  doi = {10.1051/0004-6361/202039350}
}

@ARTICLE{Tuson2023,
       author = {{Tuson}, A. and {Queloz}, D. and {Osborn}, H.~P. and {Wilson}, T.~G. and {Hooton}, M.~J. and {Beck}, M. and {Lendl}, M. and {Olofsson}, G. and {Fortier}, A. and {Bonfanti}, A. and {Brandeker}, A. and {Buchhave}, L.~A. and {Collier Cameron}, A. and {Ciardi}, D.~R. and {Collins}, K.~A. and {Gandolfi}, D. and {Garai}, Z. and {Giacalone}, S. and {Gomes da Silva}, J. and {Howell}, S.~B. and {Patel}, J.~A. and {Persson}, C.~M. and {Serrano}, L.~M. and {Sousa}, S.~G. and {Ulmer-Moll}, S. and {Vanderburg}, A. and {Ziegler}, C. and {Alibert}, Y. and {Alonso}, R. and {Anglada}, G. and {B{\'a}rczy}, T. and {Barrado Navascues}, D. and {Barros}, S.~C.~C. and {Baumjohann}, W. and {Beck}, T. and {Benz}, W. and {Billot}, N. and {Bonfils}, X. and {Borsato}, L. and {Broeg}, C. and {Cabrera}, J. and {Charnoz}, S. and {Conti}, D.~M. and {Csizmadia}, Sz and {Cubillos}, P.~E. and {Davies}, M.~B. and {Deleuil}, M. and {Delrez}, L. and {Demangeon}, O.~D.~S. and {Demory}, B.-O. and {Dragomir}, D. and {Dressing}, C.~D. and {Ehrenreich}, D. and {Erikson}, A. and {Essack}, Z. and {Farinato}, J. and {Fossati}, L. and {Fridlund}, M. and {Furlan}, E. and {Gill}, H. and {Gillon}, M. and {Gnilka}, C.~L. and {Gonzales}, E. and {G{\"u}del}, M. and {G{\"u}nther}, M.~N. and {Hoyer}, S. and {Isaak}, K.~G. and {Jenkins}, J.~M. and {Kiss}, L.~L. and {Laskar}, J. and {Latham}, D.~W. and {Law}, N. and {Lecavelier des Etangs}, A. and {Curto}, G. Lo and {Lovis}, C. and {Luque}, R. and {Magrin}, D. and {Mann}, A.~W. and {Maxted}, P.~F.~L. and {Mayor}, M. and {McDermott}, S. and {Mecina}, M. and {Mordasini}, C. and {Mortier}, A. and {Nascimbeni}, V. and {Ottensamer}, R. and {Pagano}, I. and {Pall{\'e}}, E. and {Peter}, G. and {Piotto}, G. and {Pollacco}, D. and {Pritchard}, T. and {Ragazzoni}, R. and {Rando}, N. and {Ratti}, F. and {Rauer}, H. and {Ribas}, I. and {Ricker}, G.~R. and {Rieder}, M. and {Santos}, N.~C. and {Savel}, A.~B. and {Scandariato}, G. and {Schwarz}, R.~P. and {Seager}, S. and {S{\'e}gransan}, D. and {Shporer}, A. and {Simon}, A.~E. and {Smith}, A.~M.~S. and {Steller}, M. and {Stockdale}, C. and {Szab{\'o}}, Gy M. and {Thomas}, N. and {Torres}, G. and {Tronsgaard}, R. and {Udry}, S. and {Ulmer}, B. and {Van Grootel}, V. and {Vanderspek}, R. and {Venturini}, J. and {Walton}, N.~A. and {Winn}, J.~N. and {Wohler}, B.},
        title = "{TESS and CHEOPS discover two warm sub-Neptunes transiting the bright K-dwarf HD 15906}",
      journal = {\mnras},
         year = 2023,
        month = aug,
       volume = {523},
       number = {2},
        pages = {3090-3118},
          doi = {10.1093/mnras/stad1369},
archivePrefix = {arXiv},
       eprint = {2306.04511},
 primaryClass = {astro-ph.EP},
       adsurl = {https://ui.adsabs.harvard.edu/abs/2023MNRAS.523.3090T}
}

@ARTICLE{Harris2020,
       author = {{Harris}, Charles R. and {Millman}, K. Jarrod and {van der Walt}, St{\'e}fan J. and {Gommers}, Ralf and {Virtanen}, Pauli and {Cournapeau}, David and {Wieser}, Eric and {Taylor}, Julian and {Berg}, Sebastian and {Smith}, Nathaniel J. and {Kern}, Robert and {Picus}, Matti and {Hoyer}, Stephan and {van Kerkwijk}, Marten H. and {Brett}, Matthew and {Haldane}, Allan and {del R{\'\i}o}, Jaime Fern{\'a}ndez and {Wiebe}, Mark and {Peterson}, Pearu and {G{\'e}rard-Marchant}, Pierre and {Sheppard}, Kevin and {Reddy}, Tyler and {Weckesser}, Warren and {Abbasi}, Hameer and {Gohlke}, Christoph and {Oliphant}, Travis E.},
        title = "{Array programming with NumPy}",
      journal = {\nat},
         year = 2020,
        month = sep,
       volume = {585},
       number = {7825},
        pages = {357-362},
          doi = {10.1038/s41586-020-2649-2},
archivePrefix = {arXiv},
       eprint = {2006.10256},
 primaryClass = {cs.MS},
       adsurl = {https://ui.adsabs.harvard.edu/abs/2020Natur.585..357H}
}

@article{Virtanen2020,
  title={SciPy 1.0: fundamental algorithms for scientific computing in Python},
  author={Pauli Virtanen and Ralf Gommers and Travis E. Oliphant and Matt Haberland and Tyler Reddy and David Cournapeau and Evgeni Burovski and Pearu Peterson and Warren Weckesser and Jonathan Bright and St{\'e}fan J. van der Walt and Matthew Brett and Joshua Wilson and K. Jarrod Millman and Nikolay Mayorov and Andrew R. J. Nelson and Eric Jones and Robert Kern and Eric Larson and C J Carey and Ilhan Polat and Yu Feng and Eric W. Moore and J. Vanderplas and Denis Laxalde and Josef Perktold and Robert Cimrman and Ian Daniel Henriksen and E. A. Quintero and Charles R. Harris and A. M. Archibald and Ant{\^o}nio H. Ribeiro and Fabian Pedregosa and Paul van Mulbregt and Aditya Alessandro Pietro Alex Andreas Andreas Anthony Ant Vijaykumar Bardelli Rothberg Hilboll Kloeckner Sco and Aditya Vijaykumar and Alessandro Pietro Bardelli and Alex Rothberg and Andreas Hilboll and Andre Kloeckner and Anthony M. Scopatz and Antony Lee and Ariel S. Rokem and C. Nathan Woods and Chad Fulton and Charles Masson and Christian H{\"a}ggstr{\"o}m and Clark Fitzgerald and David A. Nicholson and David R. Hagen and Dmitrii V. Pasechnik and Emanuele Olivetti and Eric A. Martin and E. Wieser and Fabrice Silva and Felix Lenders and Florian Wilhelm and Gert Young and Gavin A. Price and Gert-Ludwig Ingold and Gregory E. Allen and Gregory R. Lee and Herv{\'e} Audren and Irvin Probst and Jorg P. Dietrich and Jacob Silterra and James T. Webber and Janko Slavic and Joel Nothman and Johannes Buchner and Johannes Kulick and Johannes L. Sch{\"o}nberger and Jos{\'e} Vin{\'i}cius de Miranda Cardoso and Joscha Reimer and Joseph E. Harrington and Juan Luis Cano Rodr{\'i}guez and Juan Nunez-Iglesias and Justin Kuczynski and Kevin Lee Tritz and Martin Dr Thoma and Matt Newville and Matthias K{\"u}mmerer and Maximilian Bolingbroke and Michael Tartre and Mikhail Pak and Nathaniel J. Smith and Nikolai Nowaczyk and Nikolay Shebanov and Oleksandr Pavlyk and Per Andreas Brodtkorb and Perry Lee and Robert T. McGibbon and Roman Feldbauer and Sam Lewis and Sam Tygier and Scott Sievert and Sebastiano Vigna and Stefan Peterson and Surhud More and Tadeusz Pudlik and Taku Oshima and Thomas J. Pingel and Thomas P. Robitaille and Thomas Spura and Thouis Raymond Jones and Tim Cera and Tim Leslie and Tiziano Zito and Tom Krauss and U. Upadhyay and Yaroslav O. Halchenko and Y. V{\'a}zquez-Baeza},
  journal={Nature Methods},
  year={2020},
  volume={17},
  pages={261 - 272}
}

@ARTICLE{Hunter2007,
       author = {{Hunter}, John D.},
        title = "{Matplotlib: A 2D Graphics Environment}",
      journal = {Computing in Science and Engineering},
         year = 2007,
        month = may,
       volume = {9},
       number = {3},
        pages = {90-95},
          doi = {10.1109/MCSE.2007.55},
       adsurl = {https://ui.adsabs.harvard.edu/abs/2007CSE.....9...90H}
}

@ARTICLE{Robitaille2013,
       author = {{Astropy Collaboration} and {Robitaille}, Thomas P. and {Tollerud}, Erik J. and {Greenfield}, Perry and {Droettboom}, Michael and {Bray}, Erik and {Aldcroft}, Tom and {Davis}, Matt and {Ginsburg}, Adam and {Price-Whelan}, Adrian M. and {Kerzendorf}, Wolfgang E. and {Conley}, Alexander and {Crighton}, Neil and {Barbary}, Kyle and {Muna}, Demitri and {Ferguson}, Henry and {Grollier}, Fr{\'e}d{\'e}ric and {Parikh}, Madhura M. and {Nair}, Prasanth H. and {Unther}, Hans M. and {Deil}, Christoph and {Woillez}, Julien and {Conseil}, Simon and {Kramer}, Roban and {Turner}, James E.~H. and {Singer}, Leo and {Fox}, Ryan and {Weaver}, Benjamin A. and {Zabalza}, Victor and {Edwards}, Zachary I. and {Azalee Bostroem}, K. and {Burke}, D.~J. and {Casey}, Andrew R. and {Crawford}, Steven M. and {Dencheva}, Nadia and {Ely}, Justin and {Jenness}, Tim and {Labrie}, Kathleen and {Lim}, Pey Lian and {Pierfederici}, Francesco and {Pontzen}, Andrew and {Ptak}, Andy and {Refsdal}, Brian and {Servillat}, Mathieu and {Streicher}, Ole},
        title = "{Astropy: A community Python package for astronomy}",
      journal = {\aap},
         year = 2013,
        month = oct,
       volume = {558},
          eid = {A33},
        pages = {A33},
          doi = {10.1051/0004-6361/201322068},
archivePrefix = {arXiv},
       eprint = {1307.6212},
 primaryClass = {astro-ph.IM},
       adsurl = {https://ui.adsabs.harvard.edu/abs/2013A&A...558A..33A}
}

@article{Pepe2010,
  author  = {Pepe, F. and Cristiani, S. and Rebolo, R. and Santos, N. C. and Dekker, H. and Mégevand, D. and Zerbi, F. M. and Cabral, A. and Di Marcantonio, P. and Figueira, P. and others},
  title   = {ESPRESSO: the Echelle SPectrograph for Rocky Exoplanets and Stable Spectroscopic Observations},
  journal = {Proceedings of the SPIE},
  volume  = {7735},
  pages   = {77350F},
  year    = {2010},
  doi     = {10.1117/12.857122}
}
\bibliographystyle{aasjournal}

%%%%%%%%%%%%%%%%%%%%%%%%%%%%%%%%%%%%%%%%%%%%%%%%%%%%%%%%%%%%%%%%%%
\clearpage
\appendix
\label{sect:appen}
%%%%%%%%%%%%%%%%%%%%%%%%%%%%%%%%%%%%%%%%%%%%%%%%%%%%%%%%%%%%%%%%%%

This appendix summarizes the forward-modeling experiments most directly relevant to the LSF-width comparisons presented in this paper.

\vspace{0.8cm} 

%%%%%%%%%%%%%%%%%%%%%%%%%%%%%%%%%%%%%%%%%%%%%%%%%%%%%%%%%%%%
\section{Summary of Forward-Modeling Experiments}
\label{app:experiments}
%%%%%%%%%%%%%%%%%%%%%%%%%%%%%%%%%%%%%%%%%%%%%%%%%%%%%%%%%%%%

\vspace{0.5cm} 

The original forward-modeling investigation comprised
26 primary experiments and two additional configurations,
labeled 10.1 and 11.1, for a total of 28 configurations.
These experiments examined different components of the
forward model, stellar-template construction, spectral-order
selection, and detector treatment.

The present paper focuses on the experiments most directly
relevant to the fitted LSF-width parameter: experiment~\#15,
which compared detector-edge trimming strategies;
experiment~\#25, which examined the fitted LSF-width parameter
across spectral orders under a common modeling
configuration; and experiment~\#26, which compared different
detector intervals within order~222. The remaining
experiments provide the methodological context for these
comparisons but are not analyzed further here. 

\vspace{0.5cm}

\begin{deluxetable}{clcccc}[h!] 
\tablecaption{Summary of the forward-modeling experiments
most relevant to the present study.
\label{tab:experiment_summary}}
\tablehead{
\colhead{Experiment} &
\colhead{Original ID} &
\colhead{Order} &
\colhead{LSF model} &
\colhead{Edge trimming} &
\colhead{Purpose}
}
\startdata
Detector-edge trimming comparison & 15 & 220 &
Gaussian & 200/400 px & LSF-width sensitivity \\
Order-dependent LSF comparison & 25 & Multiple &
Gaussian & 400 px & Order dependence \\
Detector-interval comparison & 26 & 222 &
Gaussian & 400 px & Detector-interval dependence \\
\enddata
\tablecomments{The original experiment identifiers are retained
for traceability.}
\end{deluxetable}

\end{document}